\documentclass[aps,prl,reprint,superscriptaddress,longbibliography,floatfix]{revtex4-1}
\usepackage{amsmath,amssymb,bm,graphicx}
\usepackage[colorlinks=false,pdfborder={0 0 0}]{hyperref}
\usepackage{CJK}
\usepackage{amsfonts}
\usepackage[usenames, dvipsnames]{color}
\usepackage{subfigure}
\usepackage{lipsum}
\usepackage{lineno}

\begin{document}

\title{Controlling Two-Photon Scattering through Chiral Symmetry}
\author{Yue Chang}
\email{yuechang7@gmail.com}
\affiliation{Beijing Academy of Quantum Information Sciences, Beijing
100193, China}

\begin{abstract}
The scattering of two photons by quantum emitters can redistribute their
individual frequencies even when the total energy is conserved. Here, we
establish a relation between chiral symmetry and two-photon scattering in
waveguide-coupled quantum systems. In the Markov regime, for emission
channels related by chiral symmetry, the chiral index of the non-Hermitian
two-excitation Hamiltonian sets a lower bound on the degeneracy of a universal resonant transition-matrix eigenvalue. When the index is maximal,
this matrix reduces to $\pm i$ times the identity. We exploit this property
in an array of atomic pairs, where an additional parity symmetry forbids
single-photon reflection and two-photon splitting. At two-photon resonance,
the array acts as a perfect mirror for a set of orthogonal
relative-frequency modes whose profiles are determined solely by the
single-excitation dynamics. By tailoring these dynamics, we achieve
near-deterministic photon-number sorting with temporal-mode preservation
using only four atomic pairs. Our results provide a route to controlling
nonlinear photon scattering through single-excitation dynamics.
\end{abstract}

\maketitle

\textit{Introduction---} The interaction of propagating photons with quantum
emitters gives rise to optical nonlinearities at the few-photon level~\cite%
{Birnbaum2005,Chang2014,Lodahl2015,Roy2017,Sheremet2023,Shi2018}. Unlike single-photon
scattering, two-photon scattering generally involves the dynamics of both
single- and two-excitation states of the emitters. The connected part of the
two-photon scattering matrix can redistribute the individual frequencies of
the incident photons while conserving their sum~\cite%
{Shi2015,Shen2007,Fan2010,Xu2015}. While such spectral redistribution can
generate correlations between photons, the resulting spectral entanglement
limits the fidelity of nonlinear photonic operations that require
preservation of the incident temporal modes~\cite%
{Shapiro2006,Gea2010,Nysteen2017}. Several approaches have been developed to
overcome this limitation, including active temporal-mode processing~\cite%
{Ralph2015} and collective scattering from multiple nonlinear sites~\cite%
{Brod2016,BrodCombes2016,Konyk2019,Schrinski2022,LevyYeyati2025}, enabling
high-fidelity photonic controlled-phase gates. More recently,
time-reversal-symmetric photon transport has also been exploited to suppress
wave-packet distortion~\cite{Tian2026}. Here, we pursue a general approach
in which symmetry imposes exact constraints on the nonlinear scattering
amplitudes.

Chiral symmetry, under which the Hermitian Hamiltonian changes sign, implies
a spectrum symmetric about zero energy. An imbalance between the dimensions
of the two chiral sectors guarantees zero-energy eigenstates, independent of
the interaction strengths~\cite{Inui1994,Schecter2018}. Relations between
chiral indices and reflection matrices have been established for
single-particle and Bogoliubov quasiparticle scattering in topological wires
and superconductors~\cite{Fulga2011,Diez2012}. Here, we consider a different
problem: nonlinear two-photon scattering in a waveguide-coupled quantum
system. In the Markov regime, the coherent and radiative couplings can give
rise to a chiral symmetry of the non-Hermitian effective Hamiltonian~\cite%
{Kawabata2019}. Unlike the single-particle scattering problem, the relevant
chiral index here is defined in the interacting two-excitation space. The
zero modes of the coherent Hamiltonian need not be dark states of the open
system, yet the chiral index constrains the resonant two-photon scattering
amplitudes.

In this Letter, we show that the chiral index bounds from below the degeneracy of a resonant transition-matrix eigenvalue fixed by symmetry, provided the emission channels are related by chiral
symmetry and the resonant resolvent exists. For a maximal index, the matrix
is $\pm i$ times the identity. We exploit this property in an array of
atomic pairs coupled to a bidirectional waveguide, where an additional
parity symmetry forbids single-photon reflection and two-photon splitting.
At two-photon resonance, the array can perfectly reflect a set of orthogonal
relative-frequency modes. The number of these modes is determined by the
chiral index, whereas their frequency profiles can be tailored through the
single-excitation dynamics. Using four atomic pairs, we achieve
near-deterministic sorting of single- and two-photon components into
opposite propagation directions while preserving the temporal mode of
incident Gaussian pulses.

\begin{figure}[tbp]
\centering
\includegraphics[width=\columnwidth]{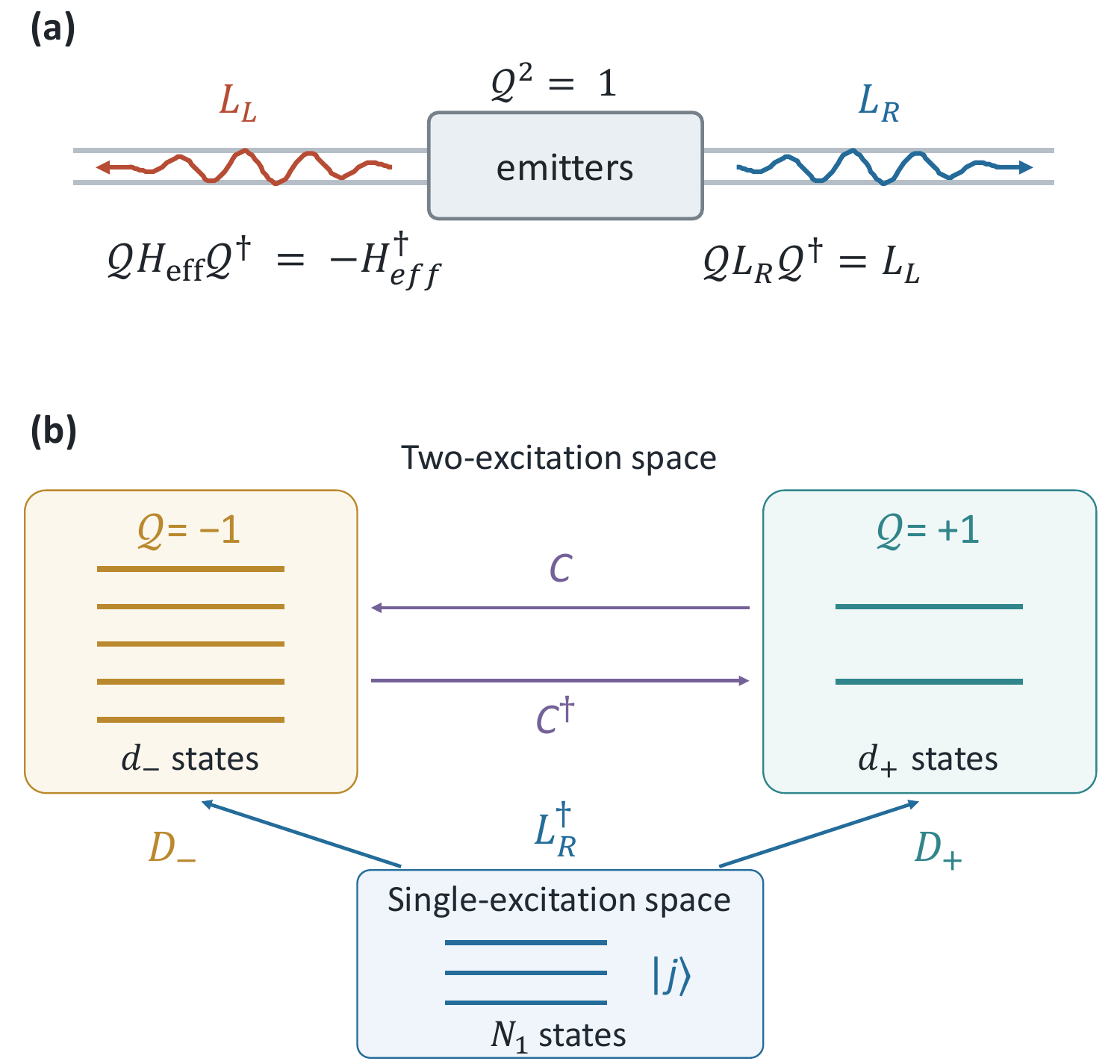}
\caption{(a) Quantum emitters coupled to a bidirectional waveguide, with $%
L_R $ and $L_L$ denoting the jump operators for the two propagation
directions. The symmetry relations hold in the Markov regime. (b) Chiral
sectors of the two-excitation space, with dimensions $d_-$ and $d_+$. The
coherent Hamiltonian couples the sectors through $C$ and $C^\dagger$, while $%
D_-$ and $D_+$ are the projections of the excitation operator $L_R^\dagger$
from the $N_1$-dimensional single-excitation space onto the respective
sectors. The horizontal lines represent basis states.}
\label{fig1}
\end{figure}

\textit{Chiral symmetry and chiral index---} Consider quantum emitters
coupled to a bidirectional waveguide via jump operators $L_{R}$ and $L_{L}$
for right- and left-propagating fields, respectively, as shown in Fig.~\ref%
{fig1}(a). In the Markov limit, neglecting intrinsic loss and dephasing,
photon scattering is governed by the non-Hermitian effective Hamiltonian $H_{%
\mathrm{eff}}=H-i\sum_{\alpha =L,R}L_{\alpha }^{\dagger }L_{\alpha }/2$ and
the corresponding Green function $G(\omega )=(\omega -H_{\mathrm{eff}})^{-1}$%
~\cite{Shi2015,Chang2016}, where $H$ is the Hermitian coherent Hamiltonian
that conserves the excitation number and $L_{\alpha }$ lowers it by one.

We assume that the system possesses chiral symmetry, with a unitary
transformation $\mathcal{Q}$ ($\mathcal{Q}^{2}=1$) that conserves the
excitation number and satisfies
\begin{equation}
\mathcal{Q}H\mathcal{Q}^{\dagger }=-H,\qquad \mathcal{Q}L_{R}\mathcal{Q}%
^{\dagger }=L_{L}.  \label{eq:chiral}
\end{equation}%
Consequently, $\mathcal{Q}H_{\mathrm{eff}}\mathcal{Q}^{\dagger }=-H_{\mathrm{%
eff}}^{\dagger }$, and the spectrum of $H_{\mathrm{eff}}$ is symmetric about
the imaginary axis, with eigenvalues with nonzero real parts appearing in
pairs $(z,-z^{\ast })$. Denoting by $d_{\pm }$ the dimensions of the
two-excitation sectors with chirality $\pm 1$, we define the chiral index~%
\cite{Inui1994,Schecter2018} as
\begin{equation}
\nu =d_{-}-d_{+}.  \label{eq:index}
\end{equation}%
In the two-excitation space, this imbalance guarantees at least $|\nu |$
zero eigenvalues of $H$ and at least $|\nu |$ purely imaginary eigenvalues
of $H_{\mathrm{eff}}$, counted with algebraic multiplicity~\cite{SM}. 

To understand how the chiral index enters two-photon scattering, consider
Fig.~\ref{fig1}(b). Let $\{\lvert j\rangle\}_{j=1}^{N_1}$ be an orthonormal
basis of the single-excitation space, not necessarily of definite chirality.
We denote by $D_-$ and $D_+$ the two chiral blocks of the matrix
representation of $L_R^\dagger$, which describe the transitions to the
negative- and positive-chirality sectors upon absorption of a
right-propagating photon. The block $C$ of $H$ describes the coherent
coupling from positive to negative chirality. By Eq.~(\ref{eq:chiral}), the
corresponding chiral blocks of $L_L^\dagger\mathcal{Q}$ are $-D_-$ and $D_+$%
. We thus obtain
\begin{equation}
H_{\mathrm{eff}}^{(2)}=%
\begin{pmatrix}
-iD_{-}D_{-}^{\dagger } & C \\
C^{\dagger } & -iD_{+}D_{+}^{\dagger }%
\end{pmatrix}%
.
\end{equation}
The coherent interactions couple opposite chiral sectors, while the
radiative terms act within each sector. When both photons are absorbed
before either is reemitted, the two-excitation dynamics enter the scattering
amplitude. For two incident right-propagating and two outgoing
left-propagating photons, the associated transition operator is $%
M_T(E)=L_LG(E)L_R^\dagger$, where $E$ is the total photon detuning in the
rotating frame and $G(E)$ is the two-excitation Green function. We use the
same notation $M_T(E)$ for its matrix in the chiral-related initial and
final bases, with entries $\langle j\rvert\mathcal{Q}^\dagger M_T(E)\lvert
l\rangle$.

At two-photon resonance ($E=0$), provided $G(0)$ exists, we denote by $%
X_{\pm }$ the two chiral blocks of $G(0)L_{R}^{\dagger }$, so that $%
M_{T}(0)=-D_{-}^{\dagger }X_{-}+D_{+}^{\dagger }X_{+}$. For $\nu >0$, the
negative-chirality block of the resolvent equation, $iD_{-}D_{-}^{\dagger
}X_{-}-CX_{+}=D_{-}$, can be rewritten as
\begin{equation}
\begin{pmatrix}
D_{-} & C%
\end{pmatrix}%
\begin{pmatrix}
iD_{-}^{\dagger }X_{-}-\mathbb{I}_{N_{1}} \\
-X_{+}%
\end{pmatrix}%
=0.  \label{eq:rank}
\end{equation}%
The columns of $(D_{-}\;\;C)$ describe the radiative and coherent couplings
to the negative-chirality sector, as illustrated in Fig.~\ref{fig1}(b), and
must span the entire sector. Otherwise, a nonzero vector $v$ satisfying $D_{-}^{\dagger
}v=C^{\dagger }v=0$ would give a zero-energy dark state $(v,0)$,
contradicting the existence of $G(0)$. Thus $(D_{-}\;\;C)$ has full row rank
$d_{-}$ and $N_{1}+d_{+}$ columns, so its null space has dimension $%
N_{1}-\nu $ and $\nu \leq N_{1}$. By Eq.~(\ref{eq:rank}), the columns of the
second matrix in the product lie in this null space, so its rank cannot
exceed $N_{1}-\nu $. Noting that

\begin{equation}
M_{T}(0)-i\mathbb{I}_{N_{1}}=%
\begin{pmatrix}
i\mathbb{I}_{N_{1}} & -D_{+}^{\dagger }%
\end{pmatrix}%
\begin{pmatrix}
iD_{-}^{\dagger }X_{-}-\mathbb{I}_{N_{1}} \\
-X_{+}%
\end{pmatrix}%
,
\end{equation}%
we obtain $\operatorname{rank}[M_{T}(0)-i\mathbb{I}_{N_{1}}]\leq N_{1}-\nu $.
Interchanging the two chiral sectors gives the corresponding result for
negative $\nu $. We thus arrive at the general relation
\begin{equation}
\dim \ker [M_{T}(0)-i\,\operatorname{sgn}(\nu )\mathbb{I}_{N_{1}}]\geq |\nu |,\qquad
\nu \neq 0,  \label{eq:theorem}
\end{equation}%
where $\ker A$ denotes the null space of $A$. Moreover, the nonsingularity
of $H_{\mathrm{eff}}^{(2)}$ requires $|\nu |\leq N_{1}$.

When the chiral index reaches its maximal magnitude, we obtain
\begin{equation}
M_T(0)=\pm i\mathbb{I}_{N_1},\qquad \nu=\pm N_1.  \label{eq:identity}
\end{equation}
Consequently, the resonant transition matrix in this case is determined solely
by the chiral index, irrespective of the coherent interaction and radiative
coupling strengths, as long as the symmetry is preserved and no zero-energy
dark states emerge. If a zero-energy eigenstate of $H$ is annihilated by
both jump operators, $G(0)$ does not exist. However, such a dark state
cannot be reached by photon absorption, and the transition matrix remains
finite in the retarded limit. Equation~(\ref{eq:theorem}) then holds with
the reduced chiral index obtained by excluding the zero-energy dark states~%
\cite{SM}.

\begin{figure}[tbp]
\centering
\includegraphics[width=\columnwidth]{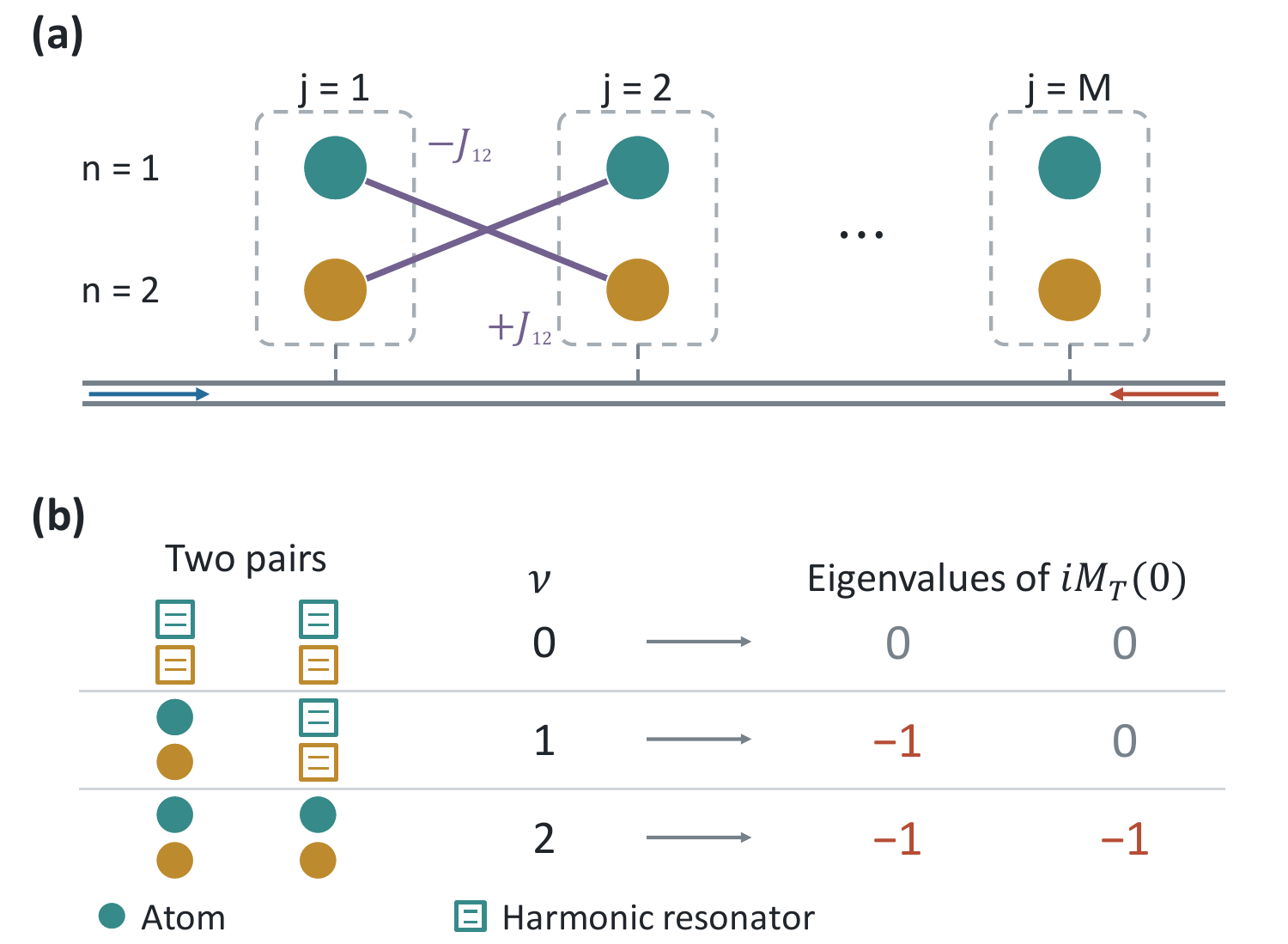}
\caption{(a) Array of $M$ atomic pairs coupled to a bidirectional waveguide.
The interpair exchange interactions $-J_{12}$ and $+J_{12}$ are illustrated
for the first two pairs. (b) Control of the chiral index at fixed
single-excitation dynamics in a system of two pairs. Replacing
harmonic-resonator pairs by atomic pairs changes the chiral index from $0$
to $1$ and $2$, and the eigenvalues of $iM_T(0)$ change from $(0,0)$ to $%
(-1,0)$ and $(-1,-1)$, respectively, for regular configurations.}
\label{fig2}
\end{figure}

\textit{Symmetry-protected photon sorting---} We apply the resonant identity
to photon-number sorting~\cite%
{Witthaut2012,Ralph2015,Yang2022,Konyk2017,Alushi2023,Nielsen2026}, aiming
to separate single photons and photon pairs into opposite propagation
directions while preserving their temporal modes.

Consider $M$ pairs of identical two-level atoms with transition frequency $%
\omega _{0}$ coupled to a bidirectional waveguide, as illustrated in Fig.~%
\ref{fig2}(a). Each atom has a ground state $\lvert g\rangle$ and an
excited state $\lvert e\rangle$. In a frame rotating at $\omega_0$, the
coherent Hamiltonian and jump operators are
\begin{align}
H& =\sum_{j<l}J_{jl}\left( -\sigma _{j,1}^{\dagger }\sigma _{l,2}+\sigma
_{j,2}^{\dagger }\sigma _{l,1}+\mathrm{H.c.}\right) ,  \label{eq:H} \\
L_{\alpha }& =\sum_{j=1}^{M}V_{j}(\sigma _{j,1}+is_{\alpha }\sigma _{j,2}),
\label{eq:L}
\end{align}
where $\sigma _{j,n}$ denotes the lowering operator of the $n$th atom in the
$j$th pair, $s_{R}=1$, $s_{L}=-1$, and $J_{jl}$ and $V_{j}$ are real
parameters. Since the coherent interactions couple only atoms on opposite
sublattices, the transformation $\mathcal{Q}=\exp (i\pi \sum_{j}\sigma
_{j,2}^{\dagger }\sigma _{j,2})$ satisfies Eq.~(\ref{eq:chiral}). This model
can be implemented with conventional atoms at $m_{j}\lambda _{0}$ and $%
(m_{j}+3/4)\lambda _{0}$ ($m_j$ are increasing integers and $\lambda_0$ is
the resonant wavelength), after canceling intrapair exchange~\cite%
{Konyk2017,Konyk2019}; alternatively, giant-atom coupling geometries
eliminate that exchange~\cite{Kockum2014,Kockum2018,Kannan2020}. In these
realizations, the corresponding waveguide-mediated interpair exchange gives $%
J_{jl}=V_{j}V_{l}$, while tunable couplers allow independent control of $%
J_{jl}$~\cite{Chen2014,Yan2018,Sung2021,SM}.

The system possesses an additional parity symmetry. Under the transformation
$\mathcal{P}$ defined by $\mathcal{P}\sigma _{j,1}\mathcal{P}^{\dagger
}=i\sigma _{j,2}$ and $\mathcal{P}\sigma _{j,2}\mathcal{P}^{\dagger
}=-i\sigma _{j,1}$, we have
\begin{equation}
\mathcal{P}H\mathcal{P}^{\dagger }=H,\qquad \mathcal{P}L_{\alpha }\mathcal{P}%
^{\dagger }=s_{\alpha }L_{\alpha }.  \label{eq:parity}
\end{equation}
For right-propagating input and atoms initially and finally in the ground
state $\lvert 0\rangle$, an odd number of outgoing left-propagating photons
is forbidden. For complete scattering in the absence of intrinsic losses,
the single-photon transmission probability is $P_R=1$, and the two-photon
probabilities obey $P_{RL}=0$ and $P_{RR}+P_{LL}=1$, where $%
P_{\alpha\alpha^\prime}$ is the probability of finding the two outgoing
photons in directions $\alpha$ and $\alpha^\prime$.

Besides forbidding these scattering channels, parity symmetry restricts the
scattering dynamics to excitation subspaces in which the chiral index
reaches its maximal value $\nu=N_1=M$. The single-excitation states $\lvert
R_{j}\rangle $ and $\lvert L_{j}\rangle $, in which pair $j$ occupies $%
(\lvert eg\rangle \mp i\lvert ge\rangle )/\sqrt{2}$, have opposite parity
and are exchanged by $\mathcal{Q} $. The even-parity two-excitation subspace
is spanned by the negative-chirality states $\lvert
2_j\rangle\equiv\sigma_{j,1}^\dagger \sigma_{j,2}^\dagger\lvert 0\rangle$
and $(\lvert R_jR_l\rangle-\lvert L_jL_l\rangle)/\sqrt{2}$, and the
positive-chirality states $(\lvert R_jR_l\rangle+\lvert L_jL_l\rangle)/\sqrt{%
2}$, where $j<l$ for states involving distinct atomic pairs. Thus $d_{\pm
}=M(M\mp 1)/2$ and $\nu =M$. Since $L_{R}$ and $L_{L}$ connect this sector
exclusively to the $M$-dimensional subspaces spanned by $\lvert R_{j}\rangle
$ and $\lvert L_{j}\rangle $, respectively, the maximal-index conditions are
satisfied. Equation~(\ref{eq:identity}) then gives
\begin{equation}
\left\langle L_{j}\right\vert L_{L}G(0)L_{R}^{\dagger }\lvert R_{l}\rangle
=i\delta _{jl},  \label{eq:atomicidentity}
\end{equation}
provided \(G(0)\) exists in the even-parity two-excitation space.

Consider two incident right-propagating photons with spectral amplitude $%
\phi (E,k)$, where $E/2\pm k$ are the individual frequency detunings. The reflected wave function, expressed
in terms of the transition operator $M_{T}(E)$, is~\cite%
{Shi2015,Chang2016,SM}
\begin{align}
\psi _{LL}(p,E)& =\frac{1}{i4\pi }\int dk\,\phi (E,k)\left\langle
0\right\vert L_{L}\beta (E,p)  \notag \\
& \times M_{T}(E)\beta (E,k)L_{R}^{\dagger }\lvert 0\rangle ,
\label{eq:scattering}
\end{align}%
where  $\beta (E,k)=G(E/2-k)+G(E/2+k)$ accounts for the two possible
frequency orderings. In general, the reflected photons carry information
about both the single- and two-excitation dynamics. Remarkably, at $E=0$,
Eq.~(\ref{eq:atomicidentity}) eliminates the explicit dependence on the
two-excitation Green function, giving
\begin{equation}
\psi _{LL}(p,0)=-\sum_{j=1}^{M}b_{j}(p)\int dk\,b_{j}(k)\phi (0,k),
\label{eq:projector}
\end{equation}%
where $b_{j}(k)=i\langle R_{j}\rvert \lbrack G(k)+G(-k)]L_{R}^{\dagger
}\lvert 0\rangle /\sqrt{4\pi }$ reflects the propagation in the
single-excitation space after the first absorption. These functions are real
for the present model and satisfy $\int dk\,b_{j}(k)b_{l}(k)=\delta _{jl}$
in the absence of single-excitation dark states~\cite{SM}. Thus, any
superposition of the $b_{j}$ is perfectly reflected at resonance, with a
phase of $\pi $, whereas modes orthogonal to all the $b_{j}$ are not
reflected. The reflected spectral weight is $\sum_{j}|\int dk\,b_{j}(k)\phi
(0,k)|^{2}$. The chiral index fixes the number of perfectly reflected modes,
while their profiles can be changed by tuning the single-excitation dynamics.
For finite-bandwidth pulses, the response at nonzero $E$ must also be taken
into account.

Perfect reflection does not require a maximal chiral index.
To illustrate this, we replace $M-q$ atomic pairs by
harmonic-resonator pairs ($0<q<M$), leaving the single-excitation
dynamics unchanged. Each atomic pair excludes one
positive-chirality state from the purely harmonic system,
yielding $\nu=q$. The corresponding correction to the
two-excitation Green function has rank at most $q$~\cite{SM}.
Together with Eq.~(\ref{eq:theorem}) and the anti-Hermiticity
of $M_T(0)$, this gives, for regular configurations, exactly
$q$ eigenvalues of $iM_T(0)$ equal to $-1$, with the others
zero, as shown in Fig.~\ref{fig2}(b). In the absence of
single-excitation dark states, there are thus exactly $q$
perfectly reflected modes at resonance. Their number can
be controlled without changing the single-photon response,
although their profiles generally also depend on the
two-excitation dynamics for $q<M$.

\begin{figure}[tbp]
\centering
\includegraphics[width=\columnwidth]{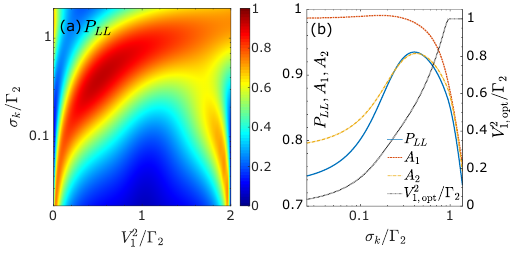}
\caption{Photon-number sorting with two atomic pairs ($M=2$) and $%
J_{12}=V_1V_2$. (a) Two-photon reflection probability $P_{LL}$ as a function
of $V_1^2/\Gamma_2$ and the spectral width $\protect\sigma_k/\Gamma_2$ of
the incident Gaussian pulse, where $\Gamma_2=(V_1^2+V_2^2)/2$. (b) $P_{LL}$
and the temporal-mode overlap amplitudes $A_1$ and $A_2$ as functions of $%
\protect\sigma_k/\Gamma_2$, evaluated at the coupling strength $V_{1,\mathrm{%
opt}}^2$ that maximizes $P_{LL}$ for each $\protect\sigma_k$. The
corresponding $V_{1,\mathrm{opt}}^2/\Gamma_2$ is shown on the right axis
(black dotted line).}
\label{fig3}
\end{figure}

For two photons in the same normalized spectral mode $f(k)$, $%
\phi(E,k)=f(E/2-k)f(E/2+k)$. We characterize sorting by $P_{LL}=\int
dp\,dE\,|\psi_{LL}(p,E)|^2$ and the overlap amplitudes $A_1=\max_{\tau_R}|%
\langle 1_{f_{\tau_R},R}\vert \Psi_{\mathrm{out}}^{(1)}\rangle|$ and $%
A_2=\max_{\tau_L}|\langle 2_{f_{\tau_L},L}\vert \Psi_{\mathrm{out}%
}^{(2)}\rangle|$. Here $\lvert \Psi_{\mathrm{out}}^{(n)}\rangle$ is the
outgoing $n$-photon state, and $\lvert n_{f_\tau,\alpha}\rangle$ denotes an $%
n$-photon Fock state in the delayed incident mode $f_\tau(k)=f(k)e^{ik\tau}$
propagating in direction $\alpha$. Ideal sorting satisfies $P_{LL}=A_1=A_2=1$%
.

For a single atomic pair, $H^{(2)}=0$ and $H_{\mathrm{eff}%
}^{(2)}=-2iV_{1}^{2}$ for the state $\lvert ee\rangle $ of negative
chirality. The resonant transition matrix $M_{T}(0)$ is exactly $i$, and
Eq.~(\ref{eq:projector}) gives perfect reflection of the relative-frequency
mode $b(k)=iV_{1}[(k+iV_{1}^{2})^{-1}+(-k+iV_{1}^{2})^{-1}]/\sqrt{2\pi }$.
An atomic pair thus acts as a mirror for two mode-matched resonant photons,
just as a single atom reflects a resonant single photon. Unlike the latter,
however, two-photon reflection requires matching both the total- and
relative-frequency distributions, which cannot be adjusted independently for
photons in the same temporal mode. For a Gaussian pulse with spectral width $\sigma_k$,
$f(k)=(2\pi\sigma_k^2)^{-1/4}\exp[-k^2/(4\sigma_k^2)]$,
the incident two-photon wave function factorizes into total-
and relative-frequency components, proportional to
$\exp[-E^2/(8\sigma_k^2)]$ and $\exp[-k^2/(2\sigma_k^2)]$,
respectively. When $V_{1}^{2}\ll \sigma _{k}$,
much of the incident spectrum lies outside the resonant response. Increasing
$V_{1}^{2}$ broadens this response but also broadens $b(k)$. For $%
V_{1}^{2}\gg \sigma _{k}$, the incident relative-frequency profile is much
narrower than $b(k)$; the atomic lifetime is then short compared with the
pulse duration, making double excitation unlikely. This competition limits
the reflection probability: for photons in the same incident mode, $%
P_{LL}\leq 3/4$, with $A_{2}^{2}\leq P_{LL}$~\cite{SM}.

Increasing $M$ increases the chiral index and hence the number of perfectly
reflected modes. The incident relative-frequency profile can then be matched
to a superposition of these modes rather than a single $b(k)$. Collective
states with different decay rates and frequency shifts also allow us to
tailor the response away from resonance. For $M=2$ and $J_{12}=V_{1}V_{2}$,
Fig.~\ref{fig3}(a) shows $P_{LL}$ as a function of $\sigma _{k}$ and $%
V_{1}^{2}$ in units of $\Gamma _{M}=\sum_{j}V_{j}^{2}/M$. Optimizing $%
V_{1}^{2}$ for each $\sigma _{k}$ at fixed $\Gamma _{2}$, as shown in
Fig.~\ref{fig3}(b), gives $P_{LL}=0.94$, $A_{1}=0.98$, and $A_{2}=0.93$ at $\sigma
_{k}\simeq 0.4\Gamma _{2}$ and $V_{1}^{2}\simeq 0.54\Gamma _{2}$. Thus,
collective scattering from two pairs greatly exceeds the single-pair bound.

By introducing direct exchange couplings, we can vary $J_{jl}$ independently
of $V_j$ and $V_l$. This reshapes the collective single-excitation modes and
the response away from resonance, while preserving both symmetries and Eq.~(%
\ref{eq:atomicidentity}) in regular configurations. With four atomic pairs
and four independently tunable direct interpair exchanges, optimization at $%
\sigma_k=0.4\Gamma_4$ gives $P_{LL}=0.994$, $A_1=0.999$, and $A_2=0.991$. In
comparison, under the constraint $J_{jl}=V_jV_l$ we obtain $P_{LL}=0.945$, $%
A_1=0.960$, and $A_2=0.940$ at the same width. The optimized parameters and
numerical methods are given in the Supplemental Material~\cite{SM}. The
increase in both reflection probability and overlap amplitudes shows that
exchange interactions improve the matching to the incident modes.

\begin{figure}[tbp]
\centering
\includegraphics[width=\columnwidth]{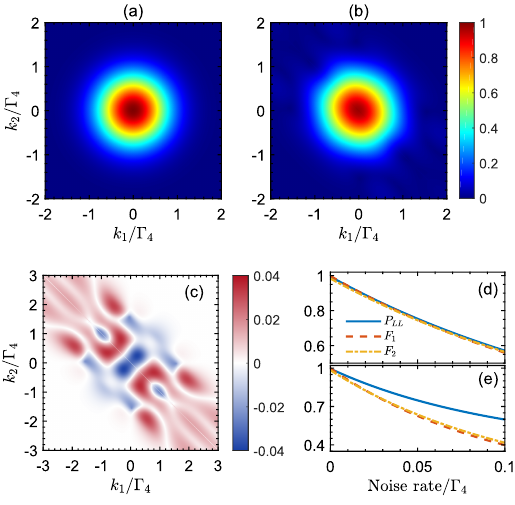}
\caption{Sorting with four atomic pairs and independently tunable exchange
interactions. Magnitudes of (a) $f(k_1)f(k_2)$ for a Gaussian pulse with $%
\protect\sigma_k=0.4\Gamma_4$ and (b) $\protect\psi_{LL}(k_1,k_2)$; (c)
their difference $|\protect\psi_{LL}|-|f(k_1)f(k_2)|$ (all in units of $%
\Gamma_4^{-1}$). (d),(e) Reflection probability $P_{LL}$ and target-mode
probabilities $F_1$ and $F_2$ versus intrinsic decay $\protect\gamma$ and
pure dephasing $\protect\gamma_\protect\phi$, respectively, with the other
parameters as in (b).}
\label{fig4}
\end{figure}

To visualize mode preservation, we compare the magnitudes of the incident
and reflected wave functions in Figs.~\ref{fig4}(a) and \ref{fig4}(b),
respectively. Their difference, shown in Fig.~\ref{fig4}(c), is less than
approximately $2\%$ of the peak incident amplitude along $k_1+k_2=0$,
indicating good matching to the perfectly reflected modes. Larger deviations
occur away from resonance, where Eq.~(\ref{eq:projector}) no longer holds,
but remain within approximately $4\%$ over the displayed range. 

Finally, we examine intrinsic decay and pure dephasing. To account for the
mixed state of the outgoing photons, we calculate the probabilities $F_{1}$
and $F_{2}$ of finding them in the desired propagation directions and
delayed incident modes, maximized over the respective delays, using a
master-equation framework with auxiliary temporal modes~\cite{SM}. They
reduce to $A_{1}^{2}$ and $A_{2}^{2}$ without imperfections. Both
imperfections reduce $P_{LL}$, as shown in Figs.~\ref{fig4}(d) and \ref{fig4}%
(e). However, $F_{2}/P_{LL}$, the probability of finding the reflected pair
in the desired temporal mode, is nearly unchanged under decay and decreases
substantially under dephasing, which also affects photon coherence. In superconducting waveguide QED experiments, radiative decay
rates of $2\pi\times(10$--$100)$ MHz can be achieved
\cite{Sheremet2023}, while intrinsic relaxation times of
hundreds of $\mu$s have been demonstrated in superconducting
qubits~\cite{Tuokkola2025}. Pure dephasing rates can be
as low as $2\pi\times8$ kHz~\cite{Kannan2023}.
These experimental parameters are compatible with the regime of
high sorting efficiency and temporal-mode preservation, as shown
in Figs.~\ref{fig4}(d) and \ref{fig4}(e).

\textit{Conclusion and outlook---} In summary, we have shown that the chiral index of the non-Hermitian
two-excitation Hamiltonian constrains the resonant transition matrix,
which reduces to $\pm i$ times the identity when the index is maximal.
In an array of atomic pairs, an additional parity symmetry forbids
single-photon reflection and two-photon splitting. The interplay of
these two symmetries allows the array to perfectly reflect a set of
two-photon modes at resonance, whose frequency profiles can be tailored
through the single-excitation dynamics. Exploiting this property, we
achieve near-deterministic photon-number sorting with temporal-mode
preservation. Our study opens a route to controlling nonlinear photon
scattering through the symmetry of the underlying light--matter system.
An extension of this work is to investigate whether similar symmetry
constraints hold for higher-order photon scattering and whether the
control mechanism persists beyond the Markov regime.

\textit{Acknowledgment---} The author thanks Tao Shi for fruitful
discussions on chiral symmetry. This work was supported by the National
Natural Science Foundation of China under Grant No. 12575008.

\bibliographystyle{apsrev4-1}
%\bibliography{ref}
\bibliography{v4.bbl}

\end{document}